# Stable between-person differences in cue integration strategies in veracity judgements

Jari Zegers[1] and Bennett Kleinberg[1,2]

[1]Department of Methodology and Statistics, Tilburg University, Tilburg, The Netherlands
[2]Department of Security and Crime Science, University College London, London, UK

**Abstract**

How people integrate cues into a veracity judgement is a central but unresolved question in deception detection research. Across two preregistered studies ($n = 59$; $n = 55$), we formally modelled four decision strategies - the non-compensatory take-the-best (TTB) heuristic, the compensatory tallying and weighted additive strategies, and guessing - using hierarchical Bayesian latent class models. In both studies, the models suggest that participants applied a single strategy throughout but differed in which strategy they applied. Which strategy dominated changed with how cues were presented. When cues were embedded in written statements (Study 1), TTB was most prevalent, but judgements were additionally shaped by the semantic content of stimuli and cues rather than by cue validities alone. When cues were presented as explicit profiles (Study 2), tallying was the most prevalent strategy. Together, the findings suggest that cue integration in veracity judgements appears to be a stable within-person characteristic that differs depending on how information is presented.

Corresponding author: Jari Zegers J.Zegers@tilburguniversity.edu

# Introduction

Humans are notoriously poor at detecting deception when unaided. The average accuracy is estimated at 54% (Bond & DePaulo, 2006), only marginally above the 50% baseline expected by chance. Explanations for this low rate have focused on which cues drive veracity judgements, often through questionnaires to capture explicit beliefs about cues to deception (e.g., Akehurst et al., 1996; Strömwall & Granhag, 2003; Zuckerman et al., 1981). Cross-culturally, participants report relying on non-diagnostic non-verbal cues, such as gaze aversion (The Global Deception Research Team, 2006). Critically, a limitation of questionnaire-based methodology is that participants might deviate from their beliefs about deception when making actual veracity judgements.

The Lens model (Brunswik, 1952) addresses this limitation. Judgements are conceptualised as inferences drawn from multiple probabilistic cues in an uncertain environment, and the model separates ecological validity (i.e., the degree to which the cues relate to the criterion) from cue utilisation (i.e., the degree to which cues relate to judgements of the criterion). A meta-analysis applying the Lens Model framework to veracity judgements found correspondence between cue validity and cue utilisation (Hartwig & Bond, 2011), suggesting accuracy in deception detection is limited not due to reliance on incorrect cues, but rather due to weak correspondence between cues and veracity (see also DePaulo et al., 2003). However, while the Lens Model framework captures what information correlates with final judgements, it fails to capture the processes through which participants integrate information into a veracity judgement.

## The Adaptive Lie Detector Account

A theoretical framework that explicitly addresses the cognitive processes involved in veracity judgements is the Adaptive Lie Detector Account (ALIED; Street, 2015). ALIED posits that during veracity judgements, individuals adaptively consider both individuating and context-general information, modelled as a rational Bayesian reasoner. ALIED explains the 54% accuracy rate through a lack of available diagnostic information in typical experimental tasks. Recently, ALIED has been translated into a formal computational cognitive infrastructure, which allows researchers to test explicit cognitive mechanisms (Peebles & Street, 2026). A critical open question is whether individuating and context-general information are integrated in a compensatory or non-compensatory manner.

## Heuristic Decision-Making in Veracity Judgements

Models of heuristic decision-making can be distinguished by whether they are compensatory or non-compensatory (Gigerenzer & Goldstein, 1996). Such models challenge normative accounts of purely rational inference (e.g., ideal Bayesian reasoners) on the grounds of intractability and poor handling of uncertainty and instead emphasise heuristic strategies (Simon, 1955). In compensatory strategies, a score on one cue can be offset by a score on another cue, as in the weighted additive (WADD) and tallying strategies. In non-compensatory strategies no such trade-off is made, and a decision can rest on a single cue, as in the take-the-best (TTB) heuristic, which searches cues sequentially by diagnostic value (Gigerenzer & Goldstein, 1996). Four candidate strategies are formalised in the Method.

This distinction has been applied to deception detection. An empirical test of ALIED asked whether a compensatory (context-general and situation-specific information were integrated) or a non-compensatory (only the most diagnostic information is used) model better explained human judgements. Results indicated negligible differences in model performance, but the design could not separate the two accounts because participants saw only one individuating cue at a time (Street et al., 2016).

A more recent study used an updated experimental approach where participants were presented with two individuating cues simultaneously (Peebles & Street, 2026). Participants judged statements in a fictional trivia game on the basis of context-general information and individuating cues whose validities they had learned through reinforcement learning. Judgements were compensatory: adding a weakly diagnostic cue shifted judgements even when a strongly diagnostic cue was present, which a non-compensatory strategy would not predict.

A study explicitly instructing participants to use a TTB heuristic found that participants’ accuracy in deception detection improved under TTB instructions compared to participants who were free to use any cue (Verschuere et al., 2023). Across nine experiments, participants who judged freely performed at chance level, whereas those instructed to rely only on the detailedness of the statement distinguished truthful from deceptive statements. In two preregistered studies with independently validated cut-offs, classification accuracy increased from 50-52% under unguided judgements to 65-70% for single-cue judgements. The advantage also manifested against guided multi-cue judgements (59.14% to 66.41%).

## Requirements for Identifying Strategy Use

Separating compensatory from non-compensatory strategy use places four requirements on a research design. First, to more closely mimic real-world veracity judgement settings, participants must search for cues themselves. Explicitly presenting cues may enable participants to employ more complex compensatory strategies that are infeasible in real-world settings, where non-compensatory heuristics are adopted to mitigate high cognitive demand (Gigerenzer & Goldstein, 1996).

Second, the design must present at least three cues. With two cues, WADD decides in the direction of the most valid cue, as does TTB, which means the two strategies are behaviourally indistinguishable.

Presenting three cues allows trials that are diagnostic since compensatory integration can override the most valid cue.

Third, strategies must be modelled formally rather than inferred from accuracy. Tallying and WADD are both compensatory strategies and their use may affect accuracy in similar ways, so identifying strategy use requires fitting models to trial-level data.

Fourth, models must allow for between- and within-person variance in strategy use. Theoretical (Bröder, 2000; Payne et al., 1988) and methodological developments (Glöckner, 2009; Lee et al., 2019; Scheibehenne et al., 2013) emphasise both forms of variation in the application of decision-making strategies. For instance, participants may switch strategies over the course of a series of trials – referred to as a ‘cognitive toolbox’ model (Scheibehenne et al., 2013). Alternatively, there might be between-person differences in the use of strategies. Neither has been explored for veracity judgements. Aggregating across individuals and assuming homogeneity can obscure these mechanisms: if some individuals rely on a single diagnostic cue while others integrate multiple cues by validity, aggregate analyses give an incomplete picture of how veracity judgements are formed.

## Aims of this work

In the current work, we investigated which strategies best describe how people form veracity judgements and capture within- and between-person variation in strategy use. We conducted two preregistered studies and formally modelled the use of four strategies (i.e., WADD, tallying, TTB, and guessing). In Study 1, we embedded cues in transcripts based on which participants made decisions, increasing ecological validity and task complexity. However, doing so caused the semantic content of trials to influence judgements. Therefore, in Study 2, we utilised methodology from previous research and presented participants with cues directly to remove the influence of semantic content of trials on judgements. Because the two studies share the same task structure, candidate strategies, models, and analysis pipeline, we report them jointly below and flag the points at which they differ.

# Method

## Design Overview

Both studies used the same task, candidate strategies, models, and estimation pipeline, and differed in two respects. First, in Study 1 the four cues were embedded in written statements, so that participants had to identify them. We found, however, that participants’ judgements were impacted by the semantic content of the statements and cues. Therefore, in Study 2 the same four cues were presented directly as a structured cue profile, removing both the extraction step and the semantic content of the statements. Because trials were faster without reading, Study 2 used 60 rather than 30 trials. Cue–validity pairings were randomised across participants in Study 1, whereas in Study 2 validities were fixed so as to align with participants’ perceived cue–deception relationships based on the Extended Latent Class model from Study 1 (see Results) and previous literature (Bogaard et al., 2016; Hartwig & Bond, 2011). Because validity was defined as the probability that a statement was deceptive when a cue was present, aligning the text-length cue with participants’ beliefs required presenting it in the opposite polarity: the cue was “short text” in Study 1 and “long text” in Study 2. The resulting pairings were “long text” = 34%, “detailed” = 40%, “speech disturbance” = 55%, and “spontaneous self-correction” = 71%.

## Participants

Participants were recruited from the online participant pool on Prolific. In Study 1, participants were sampled in batches of 25 using a pre-registered, optional stopping rule ($BF > 10$ or $BF < 1/10$). We hit that stopping rule after the first batch of 25 participants but decided to deviate from the preregistration and collect an additional 50 participants to improve the precision of our estimates (model selection was unaffected), for a final sample of 75 participants. In Study 2, we did not apply an optional stopping rule and collected all 75 participants in a single batch. Both studies were reviewed and approved by the Ethics Committee at [ANONYMISED], and all participants provided informed consent before beginning the study.

## Procedure

On each trial, participants judged whether a statement was truthful or deceptive. In Study 1 the stimulus was a transcript of a statement, generated with a large language model to contain a specified combination of the four cues (see Stimuli); in Study 2 the stimulus was a table listing which of the four cues were present. Participants were instructed to provide their judgements based only on the four cues and their validities. Participants completed the task in two stages: (1) a training phase where participants learned about the cues and their validities and (2) a testing phase where participants provided judgements on a series of stimuli.

During the training phase, participants were shown four cues (short text, containing detail, speech disturbance, spontaneous self-correction), the validity of each cue (34%, 40%, 55%, or 71%; see below), a brief explanation of each cue, and an example. Drawing from previous work, cue validities represented how often a statement was deceptive when a cue was present (Street et al., 2016). Before the testing phase, participants completed a comprehension check assessing whether participants understood cue validity and could identify each cue. Participants could take the comprehension check until all items were answered correctly, and only then could proceed to the testing phase. Participants therefore started the task having demonstrated an understanding of the cues and validities. Participants were provided with a legend containing the four cues and their validities during the testing phase, because requiring them to also retrieve validities from memory while identifying embedded cues would have made the task prohibitively difficult (a “decision from givens”; Pachur, 2022).

## Stimuli (Study 1)

To generate the stimuli we used an open source LLM (Gemma-3-27b-it; Gemma Team et al., 2025) to generate 330 stimuli. We randomly selected 30 false recounts from the Embedded Lies Dataset (Loconte & Kleinberg, 2025), restricted to those describing a missed deadline at work, so as to limit stimulus-content effects on veracity judgements. Subsequently, we prompted the model to rewrite the recount such that it contained or did not contain the four cues according to the conditions included in the experiment. Of the 16 possible combinations of four binary cues, the five with one or no cues present are not diagnostic for the candidate strategies, so each recount was rewritten 11 times, yielding 330 stimuli.

To validate the stimuli, two independent coders, blind to conditions, coded 50 randomly selected stimuli for the presence of three of the four cues (text length could be assessed objectively). Coders’ ratings matched ground truth for 97% and 98% of codes ($n = 150$). Of the six mismatches, two reflected a genuine generation error; we therefore manually checked every stimulus in which a spontaneous correction should have been absent, identified two such stimuli, and removed the correction. Full coding details are reported in the Supplementary Materials (Section S1, Tables S1-S3).

## Cue Validities and Trial Types

We determined the validities used in the experiment by treating the decision as an optimisation problem. We performed a grid search on cue validities, aiming to find the combination of validities that maximised the number of diagnostic trials (i.e., trials where strategies yielded different judgements). Additionally, we penalised combinations where a single strategy provided the same judgement on all diagnostic trials and where the total variance across all judgements was low (implemented as a fixed penalty whenever any strategy’s judgments had zero variance across trials, plus the sum of the per-strategy variances added to the number of diagnostic trials as a tie breaker), which would make guessing a common outcome across strategies. This yielded a set of validity combinations with six diagnostic trials which are displayed in Table 1.

To achieve an adequate total number of trials, we repeated each condition multiple times. Trial type E was over-sampled, because it is the only type on which tallying yields a non-guess judgement and the only type on which TTB and WADD diverge. To account for stimulus-content and cue-content effects, we randomly assigned validities to cues and stimulus-content to conditions (rows in Table 1) for each participant in Study 1. We subsequently presented these 30 stimuli to participants in a random order. In Study 2, cue–validity pairings were held fixed (see Design Overview) and each trial type was presented proportionally more often, yielding 60 trials.

**Table 1**

*Diagnostic Cue Combinations and Judgements According to Decision Strategies in Studies 1 and 2*

| Trial type | Cue 1 (34%) | Cue 2 (40%) | Cue 3 (55%) | Cue 4 (71%) | TTB | Tally | WADD | T1 | T2 |
|---|---|---|---|---|---|---|---|---|---|
| A | 1 | 0 | 1 | 0 | Truthful | Guess | Truthful | 4/30 | 8/60 |
| B | 0 | 1 | 1 | 0 | Truthful | Guess | Truthful | 4/30 | 8/60 |
| C | 1 | 0 | 0 | 1 | Deceptive | Guess | Deceptive | 4/30 | 8/60 |
| D | 0 | 1 | 0 | 1 | Deceptive | Guess | Deceptive | 4/30 | 8/60 |
| E | 1 | 1 | 0 | 1 | Deceptive | Truthful | Truthful | 10/30 | 20/60 |
| F | 1 | 1 | 1 | 1 | Deceptive | Guess | Deceptive | 4/30 | 8/60 |

*Note.* Validities are shown as percentage in parentheses. 1s are used to indicate presence of a cue and 0s for absence. TTB = take-the-best. WADD = weighted additive decision. Each trial type (i.e., row) consists of a combination of present/absent cues, yielding judgements shown per strategy. T1 and T2 give the number of trials of each type in Study 1 (30 trials) and Study 2 (60 trials); the design is otherwise identical. Cue validities indicated the proportion of statements that was deceptive when the cue was present.

## Decision-Making Strategies

We considered four decision making strategies: weighted additive decision making (WADD), tallying, the take-the-best heuristic (TTB), and guessing.

### *Weighted Additive (WADD)*

Under WADD, a judgement is made based on a weighted sum of cues according to their validities. The weights are computed according to Equation 1, with $v_\mathrm{i}$ indicating the validity for cue $i$. Cues $x_\mathrm{i} \in \{0, 1\}$, representing present and absent respectively, are then multiplied by their weights and summed (Equation 2).

$$w_{WADD,i} = \ln\left(\frac{v_i}{1 - v_i}\right) \tag{1}$$

$$F_{WADD} = \begin{cases} 1 & \text{if } \sum w_{WADD,i} \cdot x_i > 0 \\ 0 & \text{if } \sum w_{WADD,i} \cdot x_i < 0 \\ 0.5 & \text{if } \sum w_{WADD,i} \cdot x_i = 0 \end{cases} \tag{2}$$

### *Tallying*

Under a tallying strategy, a participant counts how many cues point towards truth versus deception and chooses the option most supported by the cues (Equations 3 and 4).

$$w_{TALLY,i} = \begin{cases} 1 & \text{if } v_i > 0.5 \\ -1 & \text{if } v_i < 0.5 \\ 0 & \text{if } v_i = 0.5 \end{cases} \tag{3}$$

$$F_{TALLY} = \begin{cases} 1 & \text{if } \sum w_{TALLY,i} \cdot x_i > 0 \\ 0 & \text{if } \sum w_{TALLY,i} \cdot x_i < 0 \\ 0.5 & \text{if } \sum w_{TALLY,i} \cdot x_i = 0 \end{cases} \tag{4}$$

### *Take-The-Best Heuristic*

Under the Take-The-Best heuristic, validities are ordered from most to least discriminating. Let $v_{(i)}$ be the validity of the i-th most valid cue, such that:

$$\left|v_{(1)} - 0.5\right| \geq \left|v_{(2)} - 0.5\right| \geq \ldots \geq \left|v_{(n)} - 0.5\right| \tag{5}$$

The strategy then identifies the first cue $k$ where the cue $x_{(k)}$ is present in the stimulus (Equation 6). The stimulus is judged as deceptive if $x_{(k)}$ has a validity higher than 0.5 and as truthful if $x_{(k)}$ has a validity lower than 0.5. In case two cues are equal in strength, but point in opposite directions, or if the strongest cue has a validity of 0.5, the resulting judgement is a guess (Equation 7).

$$k = \min\{\mathrm{i} : x_{(\mathrm{i})} = 1\} \tag{6}$$

$$F_{TTB} = \begin{cases} 1 & \text{if } v_{(k)} > 0.5 \\ 0 & \text{if } v_{(k)} < 0.5 \\ 0.5 & \text{Otherwise} \end{cases} \tag{7}$$

### *Guessing*

Participants following a guessing strategy ignore all cues and respond randomly, giving a prediction of 0.5 on every trial.

## Models

In total, we fit seven models to the data: (1-4) four single strategy models, (5) a latent class model (LC model; each participant utilises only one strategy), (6) a fixed effect within-person mixture model (FEM; participants use a mixture of strategies, but strategy selection probabilities do not vary across participants), and (7) a random effect within-person mixture model (REM), in which strategy-selection probabilities vary across participants. In addition to the priors specified below, we conducted a prior sensitivity analysis (see Supplemental Materials for prior specifications).

### ***Single Strategy Models***

We modelled the probability of the response vector $\boldsymbol{y}$ for person $i$ given strategy $j$ and error rate $\varepsilon_{\mathrm{i}}$ as a product of Bernoulli distributions (Equation 8), where $\boldsymbol{y}_{\mathrm{i}}$ contains the binary responses (0 = truthful, 1 = deceptive) across all trials and $F_{jt}$ is the response expected for trial $t$ under strategy $j$. We assumed a trembling-hand error, whereby a participant follows strategy $j$ but guesses with probability $\varepsilon_{\mathrm{i}}$, so that each trial probability also includes $\frac{\varepsilon_{\mathrm{i}}}{2}$. We included a random effect for $\varepsilon_{\mathrm{i}}$, transformed to an unbounded latent parameter $E_{\mathrm{i}}$ via the standard normal cumulative distribution function $\Phi$ and assumed normal at the participant level (Equations 9–10). We specified a weakly informative normal prior for $\mu_{\varepsilon}$ (prior mean −1, i.e., an average $\varepsilon$ of approximately 16%) and an exponential prior with rate 1 for $\sigma_{\varepsilon}$.

$$p(\boldsymbol{y_i} | j, \epsilon_i) = \prod_{t=1}^{T} Bernoulli \left( y_{\boldsymbol{it}} \mid F_{jt} \cdot [1 - \epsilon_i] + \frac{\epsilon_i}{2} \right) \tag{8}$$

$$\epsilon_i = \Phi(E_i) \tag{9}$$

$$E_i \sim Normal(\mu_{\epsilon}, \sigma_{\epsilon}) \tag{10}$$

### ***Latent Class Model***

We also considered a model where each participant used only one strategy for all trials, but this strategy could differ across participants (i.e., we allowed for between-person differences but not within-person differences). To do so, we incorporated an additional parameter $\boldsymbol{\theta}$ into the model, a vector of length $j$, where $\theta_j$ indicated the probability that any given participant $i$ belonged to class (strategy) $j$, so that the likelihood becomes a $\boldsymbol{\theta}$-weighted sum over strategies of the products in Equation 8 (see Equation 11). The transformation, person-level distribution, and priors for $\varepsilon_{\mathrm{i}}$ were unchanged. For $\boldsymbol{\theta}$ we used the Dirichlet distribution with all $\alpha$ equal to 1 as a prior.

$$p(\boldsymbol{y_i} | \boldsymbol{\theta}, \boldsymbol{\epsilon_i}) = \sum_{\boldsymbol{j=1}}^{\boldsymbol{J}} \theta_{\boldsymbol{j}} \left\{ \prod_{\boldsymbol{t=1}}^{\boldsymbol{T}} Bernoulli \left( y_{\boldsymbol{it}} \mid F_{jt} \cdot [1 - \epsilon_i] + \frac{\epsilon_i}{2} \right) \right\} \tag{11}$$

### ***Fixed Effects Within-Person Mixture Model***

Next, we considered a model that incorporated within-person differences, but not between-person differences. Each participant used a mixture of strategies across all $T$ trials, with selection probabilities $\beta_j$ giving the probability of selecting strategy j on a given trial. Note that the weighted sum of products (Equation 11) was changed to a product of weighted sums (Equation 12), which moves the strategy selection process from the participant level to the trial level. We used a SoftMax transformation for $\beta$ to move strategy-selection probabilities to an unbounded scale (Equation 13), which allows a straightforward extension to random effects. To ensure identifiability we fixed the first latent strategy parameter $B_1$ to 0. We placed a standard normal prior on $B_j$, treating all strategies as equally likely a priori.

$$p(\boldsymbol{y_i} | \boldsymbol{\beta}, \boldsymbol{\epsilon_i}) = \prod_{\boldsymbol{t=1}}^{\boldsymbol{T}} \sum_{\boldsymbol{j=1}}^{\boldsymbol{J}} \left\{ \beta_j \cdot Bernoulli \left( y_{\boldsymbol{it}} \mid F_{jt} \cdot [1 - \epsilon_i] + \frac{\epsilon_i}{2} \right) \right\} \tag{12}$$

$$\beta_j = \frac{exp(B_j)}{\sum_{k=1}^{J} exp(B_k)} \tag{13}$$

### ***Random Effects Within-Person Mixture Model***

Finally, we extended the within-person mixture model with a random effect for $\beta_{\mathrm{i}}$. We assumed a normal distribution on the transformed parameter $B_{\mathrm{i}j}$ with mean $\mu_{\beta_j}$ and standard deviation $\sigma_{\beta_j}$ for each strategy (Equation 16). To ensure identifiability, we again fixed $B_{\mathrm{i}1} = 0$ for all participants, such that $\mu_{\beta_1}$ and $\sigma_{\beta_1}$ are not estimated. We used a standard normal prior for $\mu_\beta$ and an exponential prior with rate 1 for $\sigma_\beta$.

$$p(\boldsymbol{y_i} | \boldsymbol{\beta_i}, \boldsymbol{\epsilon_i}) = \prod_{\boldsymbol{t=1}}^{\boldsymbol{T}} \sum_{\boldsymbol{j=1}}^{\boldsymbol{J}} \left\{ \beta_{ij} \cdot Bernoulli \left( y_{\boldsymbol{it}} \mid F_{jt} \cdot [1 - \epsilon_i] + \frac{\epsilon_i}{2} \right) \right\} \tag{14}$$

$$\beta_{ij} = \frac{exp(B_{ij})}{\sum_{k=1}^{J} exp(B_{ik})} \tag{15}$$

$$B_{ij} \sim Normal \left( \mu_{\beta_j}, \sigma_{\beta_j} \right) \tag{16}$$

## Model Estimation and Comparison

We estimated all models using Hamiltonian Monte Carlo (HMC) in Stan (Stan Development Team, 2026) interfaced through RStan (Stan Development Team, 2025). We ran models with 4 independent chains, each consisting of 4,000 draws (including a 2,000-iteration warm-up phase), yielding a total of 8,000 post-warmup draws; draws were increased where convergence or bridge-sampling stability required it (see Results). Convergence required $\hat{R} < 1.01$ and both bulk- and tail-ESS above 400. We computed Bayes Factors (BF) using bridge sampling (through the “bridgesampling” R package; Gronau et al., 2020). Marginal-likelihood stability was assessed via the approximate relative error, treated as acceptable below 10%, with at least four bridge-sampling repetitions per model.

### Transparency statement

The current studies were preregistered on the Open Science Framework (Study 1: https://osf.io/g4h8c/overview?view_only=2c3529f0efe548d3b217c9a95042ef82; Study 2: https://osf.io/dxsfa/overview?view_only=ad13b46264cf4a36a6a5517e9be2fe4e). All data, code, materials, and Supplementary Materials are available on the Open Science Framework (https://osf.io/umq23/overview?view_only=ffc4e1d176c14f3792d3f00ef1e0e890). Deviations from the preregistrations are noted where they occur; all analyses reported as exploratory were not preregistered.

## Results

### Participant Exclusion and Descriptives

In both studies we excluded participants with missing trial data, implausibly short response times, a failed attention check (“What was your task?”), or inconsistent duplicate responses to the same trial (an interface error). In Study 1 this removed 16 of 75 participants (missing data $n = 4$; response time < 5 s on any trial $n = 12$; failed attention check $n = 4$; duplicate responses $n = 2$; some participants met multiple criteria), leaving 59 participants $M_{age} = 34.15$ years, $SD_{age} = 11.11$; 57.6% female). In Study 2, 20 of 75 participants were removed (response time <1s on any trial $n = 0$; missing data $n = 6$; failed attention check $n = 14$; inconsistent duplicate responses $n = 5$), leaving 55 participants ($M_{age} = 34.46$ years, $SD_{age} = 11.66$; 41.8% female); participants whose duplicate responses were identical across attempts were retained ($n = 7$). Of all veracity judgements, 62.6% (1,109 of 1,770) were judged deceptive in Study 1 and 50.8% (1,676 of 3,300) in Study 2.

### Model Convergence

All models eventually met the convergence criteria, though several required additional draws: the latent class model in Study 1 (10,000 draws per chain) and the random-effects within-person mixture model in Study 2 (20,000 total draws). Trace plots for all group-level parameters indicated no issues.

Bridge-sampling error exceeded 10% for the random-effects mixture model in Study 1, so we used the “warp3” method with 10 repetitions; the log marginal likelihood then ranged from −1049.187 to −1048.816, which we considered acceptable. In Study 2, bridge sampling for the random-effects mixture model failed to converge under the original priors even with 30,000 draws and 10,000 bridge-sampling iterations, so we adopted the more informative prior set for all models in that study. As such, we conducted a prior sensitivity analysis for Study 1 but not Study 2. Full convergence diagnostics are reported in the Supplementary Materials (Table S5).

### Hypotheses: Study 1

Theoretical (Gigerenzer & Brighton, 2009) and empirical work (Scheibehenne et al., 2013) indicates that people draw on a variety of cognitive tools during decision-making tasks and that they differ from one another in doing so. We expected these findings to extend to veracity judgements and specified the following hypotheses for Study 1.

Hypothesis 1.1. If participants switch between multiple strategies across trials, a “cognitive toolbox” (within-person mixture) model will provide a better fit than a single-strategy model or a latent class model in which each participant uses one strategy.

Hypothesis 1.2. If there are between-participant differences in strategy usage, a hierarchical model that estimates the variance in strategy-selection probabilities will provide a better fit than a model that assumes fixed strategy-selection probabilities across participants.

## Results: Study 1

### *Model Selection*

We selected the best fitting model using BFs. Assuming all models were equally likely a priori, we computed posterior model probabilities. The latent class model achieved the highest posterior probability, $P(Model \mid Data) > .999$; the posterior probabilities for all other models were negligible (Table S6). The BF comparing the latent class model to the random-effects mixture model was $1.10 \times 10^8$ in Study 1 (full pairwise BFs in Table S7) — extreme evidence in favour of the latent class model (Kass & Raftery, 1995). A prior sensitivity analysis confirmed that the choice of priors did not alter this conclusion (prior sets in Table S4).

These findings contradicted Hypothesis 1.1: participants used the same strategy across all trials. Hypothesis 1.2 was specified with respect to variance in the within-person mixture model and could therefore not be tested as originally written, because that model did not fit best. The superior fit of the latent class model nevertheless shows that while individuals were consistent across trials, they differed from one another in their strategy selection.

### *Strategy Prevalence*

Posterior estimates for all model parameters are displayed in Table 2. In Study 1, the most prevalent strategy was TTB, followed by tallying, guessing, and WADD, $P(\theta_{TTB} > \theta_{TALLY}) = .999$, $P(\theta_{TALLY} > \theta_{GUESS}) = .912$, $P(\theta_{GUESS} > \theta_{WADD}) = .678$. In Study 1, the trembling hand error rate was high. On the probit scale $\mu_{\varepsilon} = -0.14$, corresponding to an average error rate of 44% ($\sigma_{\varepsilon} = 0.94$; 95% of the participant population between 2% and 96%): assuming the latent class model, participants using one of the three non-guessing strategies still guessed on close to half of trials, on average.

**Table 2**

*Posterior Estimates for the Latent Class Models*

| Parameter | Study 1: LC M [95% CI] | Study 1: extended LC M [95% CI] | Study 2: LC M [95% CI] |
| --- | --- | --- | --- |
| $\theta_{TTB}$ | .66 [.51, .80] | .48 [.30, .65] | .32 [.21, .43] |
| $\theta_{TALLY}$ | .21 [.10, .35] | .34 [.19, .50] | .45 [.33, .58] |
| $\theta_{WADD}$ | .04 [.00, .13] | .05 [.00, .16] | .18 [.09, .29] |
| $\theta_{GUESS}$ | .08 [.00, .22] | .13 [.00, .34] | .06 [.01, .13] |
| $\mu_{\varepsilon}$ | −0.14 [−0.47, 0.20] | −0.23 [−0.76, 0.29] | −1.21 [−1.54, −0.91] |
| $\sigma_{\varepsilon}$ | 0.94 [0.61, 1.37] | 1.28 [0.76, 1.84] | 0.95 [0.69, 1.30] |
| $\sigma_{\gamma}$ | — | 0.14 [0.01, 0.33] | — |
| $\delta_{Short}$ | — | 0.19 [−0.06, 0.44] | — |
| $\delta_{Detail}$ | — | −0.63 [−0.88, −0.37] | — |
| $\delta_{Disturbance}$ | — | 0.53 [0.25, 0.80] | — |
| $\delta_{Correction}$ | — | 0.86 [0.61, 1.11] | — |

*Note.* $\theta_j$ represents the probability of a person selecting strategy j for all trials (30 in Study 1, 60 in Study 2). $\mu_{\varepsilon}$ and $\sigma_{\varepsilon}$ are the mean and standard deviation of the trembling-hand error on the probit scale; $\sigma_{\gamma}$ is the SD of the baseline-recount random effect; $\delta$ are cue-content effects on the log-odds of a deceptive judgement. Posterior SDs and medians are reported in the Supplementary Materials (Table S9).

### ***Absolute Model Fit and Exploratory Model Extensions***

To assess absolute model fit, we used posterior predictive checks. We computed posterior predictive p-values (PPP) for the proportion of deceptive judgements, the variance in participant-level proportions of deceptive judgements, and the variance in trial-level proportions of deceptive judgements. PPPs near the extremes indicate misfit (values close to 0 indicate systematic overestimation and values close to 1 underestimation), whereas values near .50 indicate that the model captures that property of the data.

In Study 1, the base latent class model fit poorly. It underestimated the overall proportion of deceptive judgements (observed .63 vs. replicated .56, $SD = 0.02$; $ppp > .999$) and participant-level variance in that proportion (observed 0.05 vs. replicated 0.02; $ppp > .999$), and overestimated the trial-level variance (observed 0.02 vs. replicated 0.03; $ppp = .041$). Misfit was concentrated in trial types A and B, in which one low-validity cue (55%) pointed towards deception and one cue (34% or 40%) pointed towards truth; observed proportions of deceptive judgements exceeded model estimates, suggesting that participants treated the cue to deception as more valid than its stated value, or were influenced by the semantic content of the stimuli.

Because the latent class model fit poorly in Study 1, we fit three exploratory (non-preregistered) extensions. First, allowing the error rate $\varepsilon_i$ to vary across strategies did not improve fit ($BF_{10} = 0.96$). Second, adding a random effect $\gamma_s$ for the baseline recount used to generate each stimulus improved fit substantially ($BF_{10} = 19{,}733.70$; Equations 17–19). Third, adding a fixed effect $\delta$ for cue content — on the rationale that participants may rely on pre-existing beliefs about how each cue relates to deception, not only on its stated validity — improved fit further ($BF_{10} = 8.69 \times 10^{19}$; Equation 20). We refer to this final model as the extended LC model.

$$p_{ijt} = logit^{-1} \left\{ logit \left( F_{jt} \cdot [1 - \epsilon_i] + \frac{\epsilon_i}{2} \right) + \gamma_{s[i,t]} \right\} \tag{17}$$

$$\gamma_s \sim N(0, \sigma_\gamma), \qquad s = 1, \ldots, 30 \tag{18}$$

$$p(\boldsymbol{y_i} | \boldsymbol{\theta}, \boldsymbol{\epsilon_i}) = \sum_{\boldsymbol{j=1}}^{\boldsymbol{J}} \theta_{\boldsymbol{j}} \left\{ \prod_{\boldsymbol{t=1}}^{\boldsymbol{T}} Bernoulli(y_{\boldsymbol{it}} \mid p_{ijt}) \right\} \tag{19}$$

Here $\delta$ is a vector of length four representing the effect of each cue on the log-odds of a deceptive judgement, and $C_{it}$ encodes which cues were present for person i on trial t; we placed weakly informative standard normal priors on each element of $\delta$.

$$p_{ijt} = logit^{-1}\left\{logit\left(F_{jt} \cdot [1 - \epsilon_i] + \frac{\epsilon_i}{2}\right) + \gamma_{s[i,t]} + \boldsymbol{\delta C_{it}}\right\} \tag{20}$$

The extended LC model captured the overall proportion of deceptive judgements (ppp = .369) and the trial-level variance (ppp = .284) but still underestimated the person-level variance (ppp >.999). Figure 1 (Study 1) shows the trial-level check: observed proportions fell inside the 95% predictive interval on 93% of trials, which is expected with 95% predictive intervals. Trials where the predicted intervals did not include observed proportions were trial types C and D, where participants judged deceptively somewhat less often than the model expected. This is consistent with the PPP as an indication that trial-level variance was captured in the extended LC model. Figure 2 (Study 1) shows the participant-level check and makes the person-level misfit visible: the observed distribution of participant means is wider than any replicated one, with an observed variance of 0.05 against a replicated mean of 0.02. Both figures carry the corresponding Study 2 panels, discussed below.

**Figure 1.** *Replicated and Empirical Proportion of Deceptive Judgements per Trial Type*

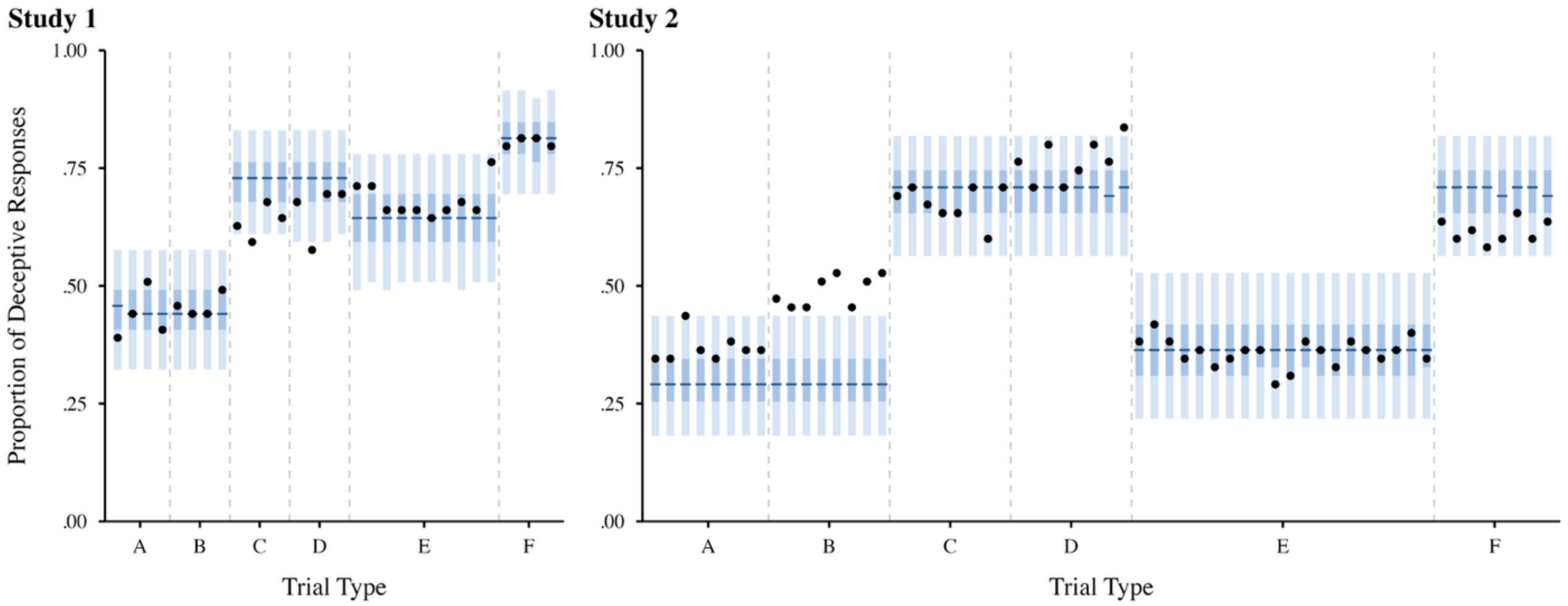

*Note.* Each panel shows one study: Study 1 (left; 30 trials) and Study 2 (right; 60 trials). Trial types are the cue combinations defined in Table 1: A = Cues 1 and 3 present; B = Cues 2 and 3; C = Cues 1 and 4; D = Cues 2 and 4; E = Cues 1, 2 and 4; F = all four cues present. Cue validities were 34%, 40%, 55% and 71% for Cues 1 to 4, respectively, which in Study 2 corresponded to “long text”, “detailed”, “speech disturbance,” and “spontaneous self-correction.” In black are the empirically observed proportions of deceptive judgements per trial; in blue are the model's replicated proportions (extended latent class model for Study 1; base latent class model for Study 2), with the 50% (dark blue) and 95% (light blue) predictive intervals. For example, trial type F (all four cues present, where both take-the-best and the weighted additive rule imply a deceptive judgement) drew deceptive judgements on .81 of trials in Study 1, and the model's

95% interval, [.69, .92], covers that value. Across all trials, the observed proportion fell within the 95% predictive interval for 93% of trials in Study 1 and 85% in Study 2. Equivalent plots for the base latent class model in Study 1 are reported in the Supplementary Materials (Figure S1).

**Figure 2.** *Replicated and Empirical Distributions of Participant Mean Judgements*

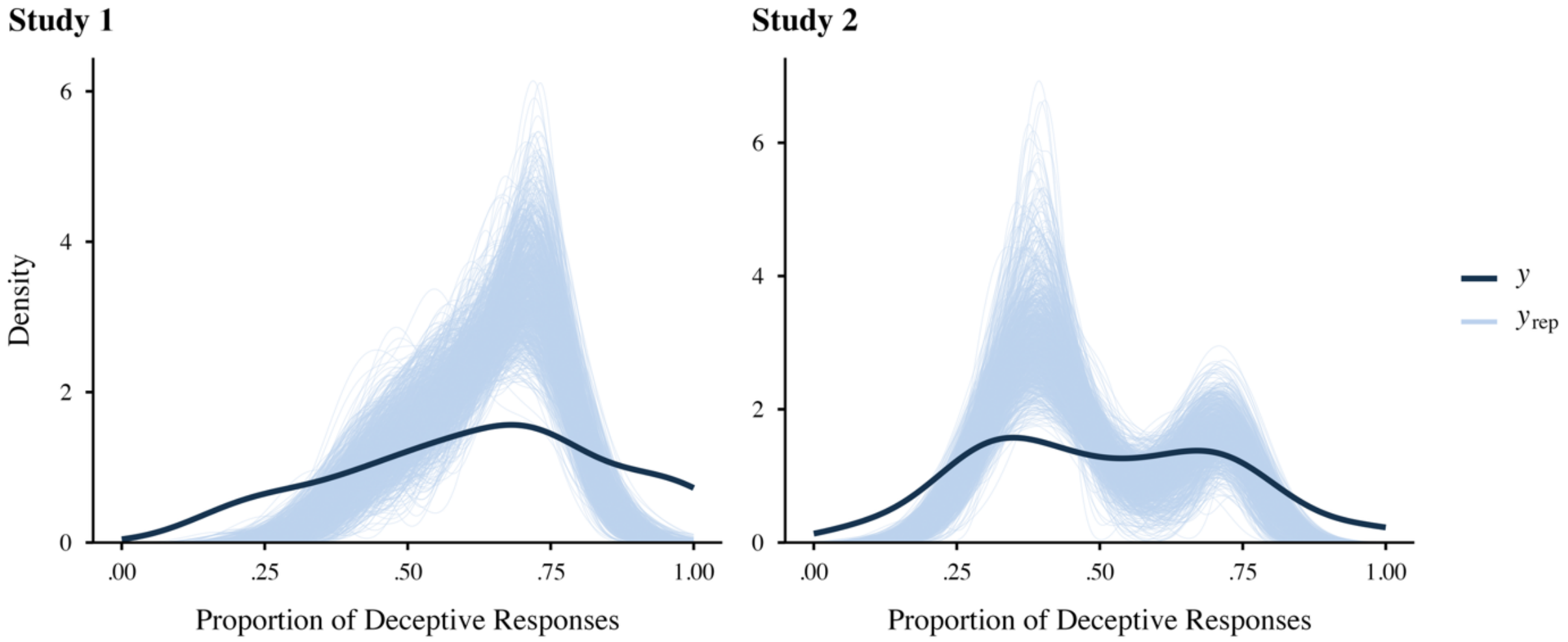

*Note.* Each panel shows one study: Study 1 (left; 59 participants, 30 trials each) and Study 2 (right; 55 participants, 60 trials each). Each curve is a kernel density of participants' mean proportion of deceptive judgements. The black line ($y$) is the empirically observed distribution; the light blue lines ($y_{rep}$) are 1,000 distributions replicated from the fitted model, one per posterior draw (extended latent class model for Study 1; base latent class model for Study 2). The observed distribution is markedly wider than any replicated one: the variance of empirical participant means was 0.05 in Study 1 and 2 against a replicated mean of 0.02 in both cases. In neither study did any of the 10,000 posterior draws reach the observed variance (ppp > .999). Participants therefore varied more in how often they judged deceptively than the model can reproduce. Equivalent plots for the base latent class model in Study 1 are reported in the Supplementary Materials (Figure S2).

Under the extended LC model in Study 1, the ordering of strategies was unchanged, but the evidence was weaker, $P(\theta_{TTB} > \theta_{TALLY}) = .844$, $P(\theta_{TALLY} > \theta_{GUESS}) = .972$, $P(\theta_{GUESS} > \theta_{WADD}) = .753$, and the average error rate fell slightly to 41% (95% CI [22%, 61%]). Three of the four cue effects excluded zero (Table 2): transcripts containing the detail cue were more likely to be judged truthful, $\delta_{Detail} = -0.63$, 95% CI [−0.88, −0.37], whereas transcripts containing the speech disturbance cue, $\delta_{Disturbance} = 0.53$, 95% CI [0.25, 0.80], and the spontaneous correction cue, $\delta_{Correction} = 0.86$, 95% CI [0.61, 1.11], were more likely to be judged deceptive. Participants were therefore influenced by what the cues meant, and not only by the validities they had been given.

## Hypotheses: Study 2

For Study 2, we specified directional predictions based on the results from Study 1 in addition to two hypotheses regarding between- and within-person differences.

Hypothesis 2.1. If most participants rely on the take-the-best heuristic, the strategy selection probabilities will follow the order: $\theta_{TTB} > \theta_{j \neq TTB}$.

Hypothesis 2.2. If most participants rely on tallying rather than WADD or guessing, the strategy selection probabilities will follow the order: $\theta_{TALLY} > \theta_{WADD}$ and $\theta_{TALLY} > \theta_{GUESS}$.

Hypothesis 2.3. If individuals systematically differ from one another in their choice of decision-making strategies (between-person variance), the latent class model will provide a better fit to the data than each of the single-strategy models.

Hypothesis 2.4. If individuals remain consistent in their strategy use across trials (absence of within-person variance), the latent class model will yield a better fit to the data than either the fixed-effects or random-effects within-person mixture models.

## Results: Study 2

### *Model Selection*

As in Study 1, we selected the best fitting model using BFs and computed posterior model probabilities while assuming all models were equally likely a priori. In Study 2, the latent class model achieved the highest posterior probability, $P(Model \mid Data) > .999$; the posterior probabilities for all other models were negligible (Table S6). The BF comparing the latent class model to the random-effects mixture model was $2.26 \times 10^{13}$ in Study 2 (full pairwise BFs in Table S8) — extreme evidence in favour of the latent class model (Kass & Raftery, 1995). The findings supported Hypotheses 2.3 and 2.4. The latent class model fit best indicating participants used the same strategy across trials but differed in which strategy they used.

### *Strategy Prevalence*

While in Study 1 TTB was most prevalent, in Study 2 the ordering changed: tallying was most prevalent, followed by TTB, WADD, and guessing, $P(\theta_{TALLY} > \theta_{TTB}) = .900$, $P(\theta_{TTB} > \theta_{WADD}) = .940$, $P(\theta_{WADD} > \theta_{GUESS}) = .975$ (see Table 2 for parameter estimates). These findings contradict Hypothesis 2.1 but support Hypothesis 2.2. Additionally, the trembling-hand error rates differed markedly between studies. In Study 2, $\mu_{\varepsilon} = -1.21$, corresponding to an average error rate of 11% ($\sigma_{\varepsilon} = 0.95$; 95% of the population between <1% and 75%) in contrast to 44% in Study 1. The lower error rate in Study 2 is consistent with the reduced task demands of judging explicit cue profiles rather than extracting cues from text.

### *Absolute Model Fit*

In Study 2, the base latent class model better captured the overall proportion of deceptive judgements (observed .51 vs. replicated .48, $SD = 0.03$; $ppp = .810$) and the trial-level variance (observed 0.03 vs. replicated 0.03; $ppp = .094$), with 85% of observed trial-level proportions inside the 95% credible bounds. The exception is visible in Figure 1 (Study 2): all eight trials of type B, on which participants viewed the "detailed" (40%) and "speech disturbance" (55%) cues, fell above the upper bound, and those eight account for all but one of the nine trials that fell outside the predictive intervals. Participants judged type B deceptive more often than the model expected, again suggesting an influence of cue content. As in Study 1, person-level variance was underestimated (observed 0.05 vs. replicated 0.02; $ppp > .999$), and Figure 2 (Study 2) shows the increased spread in the observed distribution compared to the replicated distributions.

# Discussion

We investigated human decision-making in veracity judgements in two preregistered studies, formally modelling within- and between-person variation in decision making strategies. In Study 1, participants used cues embedded in statements to make veracity judgements and the findings suggested that individuals used one strategy consistently (within-person stability) but differed in which strategy they applied (between-person variation). The most commonly applied strategy was a non-compensatory one. The data also suggested that judgements were influenced by the semantic content of the stimuli, not by cue validities alone. In Study 2, we partially replicated Study 1 and removed the potential confound of stimuli content by presenting cue profiles in fixed profiles. Participants were again consistent across trials but differed from one another. However, in contrast to Study 1, the compensatory tallying strategy was most popular in Study 2.

## Between- and Within-Person Differences

In both studies, we found strong evidence that participants did not shift strategies across trials. This is consistent with prior work that indicated participants maintain the same strategy, even when the context of the task changes such that an alternative strategy is optimal (Bröder & Schiffer, 2006). Relatedly, participants may learn to switch strategies in part because they are provided with feedback on their performance, which we did not provide in our experiments (Rieskamp & Otto, 2006). Alternatively, 30-60 trials may not have been sufficient for participants to display strategy switching. Studies that found participants switch strategies relied on datasets with 96-200 trials per participant (Lee & Gluck, 2021). Another possibility is that task parameters stayed constant throughout: participants met different cue conditions but faced no trial-to-trial change in time pressure, context, or number of cues that might prompt a strategy shift (Meißner et al., 2020; Rieskamp & Hoffrage, 2008).

Further, we found strong evidence for between-person variation in strategy use in both studies. This expands on prior research on individual differences in veracity judgements (Aamodt & Custer, 2006; Bond & DePaulo, 2008; Reinhard, 2010). That work focused on stable traits indicating that a need for cognition predicts reliance on verbal over non-verbal information (Reinhard, 2010), whereas confidence, age, experience and sex do not predict detection ability (Aamodt & Custer, 2006). Relatedly, a meta-analysis did not find evidence that individuals differ in deception detection ability beyond what was expected from random measurement noise, but found rather that people differ in their credibility when producing both deceptive and truthful statements (Bond & DePaulo, 2008). Our findings align more closely with the broad-decision making literature, where reliance on specific heuristics is related to trait-level decision-making style in every-day purchase decisions (Del Campo et al., 2016), whether participants use the recognition heuristic in the city-size task is stable over time and context (Michalkiewicz & Erdfelder, 2016), and adaptive use of the recognition heuristic is related to intelligence (Michalkiewicz et al., 2018). Such differences have been argued to require individual-level modelling (Gigerenzer & Brighton, 2009).

Our findings aligned with that evidence and demonstrated that individual differences emerge in how cues are integrated to form veracity judgements. Ignoring such differences risks masking the cognitive mechanisms underlying veracity judgements by aggregating at the group level. For example, averaging over a sample in which some judges rely on a single cue while others weigh cues against one another yields an aggregate pattern of moderate reliance on every cue – a mechanism that describes no individual judge in the sample. Future research might establish how and when such differences emerge (e.g., increasing cognitive load on the judges may incentivise the reliance on a guessing strategy) and whether they are explained by trait-level (e.g., personality, intelligence) or state-level (e.g., motivation) characteristics.

## Strategy Usage and Task Complexity

Regarding the specific strategies that were favoured, we found evidence that a heuristics approach was most popular when the task required integration of cue and stimuli information. Contrary to findings reported for the ALIED framework (Peebles & Street, 2026; Street, 2015; Street et al., 2016), most participants in our study relied on a non-compensatory rather than a compensatory strategy. That is, participants relied on the strongest cue rather than integrating multiple. Two design differences plausibly account for this. First, we embedded cues in a transcript, requiring participants to identify them; second, we presented up to four cues simultaneously rather than two. Both increase task complexity and might favour simpler, non-compensatory strategies. Study 2 supported this interpretation: when the extraction step was removed and cues were shown explicitly, the more complex compensatory tallying strategy became most prevalent.

These findings align with heuristic decision-making research, which posits that individuals handle real-world complexity by relying on heuristics (Payne et al., 1988; Shah & Oppenheimer, 2008; Tversky & Kahneman, 1974; Wang et al., 2022). Notably, one further design difference merits attention: we presented validities in a legend (a “decision from givens”; Pachur, 2022), whereas previous work had participants infer and learn them through reinforcement learning. If cognitive effort would have driven our finding of a reliance on a decision heuristic, a decision from givens would presumably have made compensatory strategies more likely. However, recent overview work found no consistent support for that assumption, and follow-up empirical work showed greater reliance on non-compensatory strategies as the number of attributes increased (Pachur, 2022), suggesting that task complexity rather than the givens-versus-learning distinction drives strategy selection.

Moreover, our analytic approach differed fundamentally from prior research. We explicitly and formally modelled strategy use in a Bayesian hierarchical framework, focusing on a higher-order, formal description of the decision-making process. In contrast, the computational translation of ALIED aimed to capture specific, lower-order cognitive processes (e.g., memory encoding and retrieval) during veracity judgement tasks (Peebles & Street, 2026). Examining the model's architecture suggests two candidate mechanisms through which the compensatory character may be instantiated (Peebles & Street, 2026): context-general information lowers, but does not exclude, the activation of memory chunks inconsistent with the context, implicitly weighting contextual against individuating information; and multiple individuating cues are integrated through spreading activation, so that judgements reflect the relative strength of all cue–veracity associations rather than the single most valid cue.

Taken together, the architecture of the ALIED computational model can be characterised as functionally compensatory (Peebles & Street, 2026). This contrasts with the non-compensatory take-the-best heuristic observed in Study 1. Future work could bridge lower-order cognitive process models with formal, macro-level descriptions of strategy use, and should allow for non-compensatory strategy use under high task complexity (e.g., when many cues are available pointing in opposite directions or when participants must extract cues from the environment) – an adjustment that could, in principle, accommodate the difference we observed between Studies 1 and 2.

Importantly, the use of simpler heuristics does not imply that participants would perform poorly on real-world veracity judgements. Instructing participants to rely only on the most valid cue improves accuracy (Verschuere et al., 2023), a result since replicated, although the benefit is not fully immune to biased nondiagnostic information (Lob et al., 2024). More broadly, heuristics are a valid and more efficient alternative to complex “rational” approaches across a range of tasks (Gigerenzer & Gaissmaier, 2011; Krueger et al., 2024): a heuristic for personnel selection outperformed logistic regression (Luan et al., 2019), and restricting information improved algorithmic prediction of criminal recidivism (Dressel & Farid, 2018).

## The Role of Context in Veracity Judgements

That participants could not decouple their judgements from stimulus and cue content highlights the role of context in deception research. Theoretical work has emphasised the importance of context when analysing the production of deceptive language (Markowitz & Hancock, 2019), however, these considerations clearly extend to the perception of deceptive language. Under the Contextual Organization of Language and Deception (COLD; Markowitz & Hancock, 2019) framework, readers of our transcripts could have drawn on the speaker’s emotional state (psychological dynamics), the goal of avoiding blame for a missed deadline (pragmatic goals), or the conventions of workplace communication (communication genre). Our findings support the role of context in veracity judgements, even when participants were explicitly instructed to rely on specific cue validities and ignore context during the task.

## Implications

Our work carries implications for theory and practice. We found evidence that participants’ approach to veracity judgements shifted with task complexity. Expecting individuals to simultaneously extract multiple verbal cues, retain the diagnostic utility of that information in memory, and render an integrated judgement in real-time is likely unfeasible. Our results suggest that such high-load environments make multi-cue integration untenable, resulting in a reliance on non-compensatory heuristics. Rather than attempting to combat this by training individuals to use complex, high-load compensatory strategies, practical interventions might be more effective if they align with the fast-and-frugal heuristics people already default to (e.g., Verschuere et al., 2023).

In addition, the strategy shift underscores a methodological and practical consideration: the format in which information is presented alters the cognitive process of the decision-maker. That finding serves as a warning against generalising results from how humans perform a task with one presentation structure (e.g., a structured table) to another (e.g., natural language). Practically, this may emphasise the importance of separating the gathering of information (i.e., cue extraction) from the final decision-making process. Such a separation is already present to some extent in existing frameworks such as Reality Monitoring (Johnson & Raye, 1981) and Criteria-Based Content Analysis (Steller & Köhnken, 1989). Study 1 nevertheless showed that participants drew on intuitive understandings of context and cues even when instructed to rely on objective validities, so isolating cue extraction from the decision process further (e.g., by delegating these steps to separate individuals or systems) may be warranted.

## Limitations and Future Research

Our models did not show good absolute fit to the data, particularly in Study 1. Controlling for cue and stimulus content, either statistically in Study 1 or experimentally in Study 2, improved model fit primarily at the trial level, though participant-level fit remained unsatisfactory. This residual misfit may reflect over-shrinkage in the hierarchical model, where individual participants are pulled too strongly towards group-level estimates. An alternative explanation lies in the selection of candidate strategies, which are well established but may not capture the process at work in this task. Other potentially relevant strategies include the minimalist heuristic, where cues are searched sequentially but in random rather than validity-ordered fashion (Gigerenzer & Goldstein, 1996), and the fluency heuristic, where judgements are based on processing ease (Reber & Schwarz, 1999). By design, the modelling approach we used is blind to strategies outside of the candidate set: participants are classified into one of the four strategies even if their behaviour reflects something else entirely. Future work could extend this methodology to a broader set of candidate strategies.

Furthermore, the design of our experiments (i.e., trials and validity values) meant strategies did not make balanced predictions. The most common strategy in Study 1 and second most common in Study 2 predicted ‘deceptive’ judgements on most trial types. Consistent with this, 62.6% and 50.8% of trials were judged as deceptive for Study 1 and 2, respectively. On the surface these contradict the truth bias in veracity judgements (Levine, 2014), but the aggregate rates here result from validities of the cues we selected combined with the strategies participants adopted. With four cues, few trial types exist on which candidate strategies make opposite predictions. A larger cue set would let future work examine base rates alongside strategy use.

A central limitation of Study 2 lies in moving from cue extraction from text to a pure focus on the integration of cues. By presenting cues in a structured table, we removed the noisy phase of text processing inherent to real-world veracity judgements. This design choice isolated strategy use but risked turning the experiment into a decision-making task devoid of context. Generalisability is further constrained by design choices made to minimise stimulus-driven variance: baseline recounts were restricted to workplace scenarios (Loconte & Kleinberg, 2025) and only four cues were used. Even the more demanding task in Study 1 pales beside the complexity of real-world veracity judgements, and in both studies cues were presented as independent sources of information, which they rarely are in practice (e.g., text length and detailedness plausibly covary). If real-world cues carry redundant information, strategy use may differ again.

## Conclusion

We found evidence of differences between, but not within, individuals in making veracity judgements. When evaluating written statements, most participants relied on a single cue, but when presented with cues explicitly, participants integrated multiple cues in a compensatory manner. Furthermore, participants could not separate the content of cues or the situational context of possible deception (i.e., the stimulus) from the task. Together, these insights underscore that veracity judgements are not made in a vacuum, highlighting the role of context in the broader deception detection process.